\documentclass[conference]{IEEEtran}
\IEEEoverridecommandlockouts
\usepackage{cite}
\usepackage{amsmath,amssymb,amsfonts}
\usepackage{algorithmic}
\usepackage{graphicx}
\usepackage{textcomp}
\usepackage{multirow}
\usepackage{makecell}
\usepackage{xcolor}
\usepackage{booktabs}
\usepackage{tabularx}
\usepackage{adjustbox}
\usepackage{array}
\usepackage{pifont}
\usepackage{listings}
\usepackage{url}

\usepackage{comment}
\usepackage{siunitx}
\usepackage{listings}
\usepackage{xcolor}
\usepackage[most]{tcolorbox}
\usepackage{tikz}
\usetikzlibrary{tikzmark,arrows.meta,calc}
\usepackage{orcidlink}
\definecolor{codegreen}{RGB}{40,140,70}
\definecolor{codeblue}{RGB}{30,90,180}
\definecolor{codepurple}{RGB}{150,60,160}
\definecolor{codegray}{RGB}{100,100,100}
\definecolor{codebg}{RGB}{248,248,248}
\definecolor{codeframe}{RGB}{215,215,215}

\lstdefinestyle{myCstyle}{
    language=C,
    backgroundcolor=\color{codebg},
    basicstyle=\ttfamily\fontsize{6.5}{8}\selectfont,
    captionpos=t,
    belowcaptionskip=6pt,
    framextopmargin=3pt,
    framexbottommargin=3pt,
    keywordstyle=\color{codeblue}\bfseries,
    commentstyle=\color{codegreen}\itshape,
    stringstyle=\color{codepurple},
    frame=single,
    rulecolor=\color{codeframe},
    frameround=tttt,
    xleftmargin=3pt,
    xrightmargin=3pt,
    framexleftmargin=3pt,
    framexrightmargin=3pt,
    framesep=4pt,
    columns=fullflexible,
    keepspaces=true,
    showstringspaces=false,
    breaklines=false,
    numbers=none,
    tabsize=4,
    morekeywords={
        PI_L2,
        CONV2D,
        INT8,
        solver_input_conv2d_int8_t,
        solver_output_conv2d_int8_t,
        on_device_solver,
        l2_double_buffering_kernel_conv2d_int8
    },
    escapeinside={(*@}{@*)}
}

\usepackage[a4paper, total={184mm,239mm}]{geometry}

\usepackage{eso-pic}
\usepackage{xcolor}
\AddToShipoutPictureFG{%
    \AtPageLowerLeft{%
        \raisebox{1.5cm}{%
            \makebox[\paperwidth][c]{%
                \large\color{gray}
                Preprint -- Accepted at the Design, Automation and Test in Europe (DATE) Conference 2027%
            }%
        }%
    }%
}
\def\BibTeX{{\rm B\kern-.05em{\sc i\kern-.025em b}\kern-.08em
    T\kern-.1667em\lower.7ex\hbox{E}\kern-.125emX}}
\begin{document}

\title{EDMA: An On-device Dynamic Neural Network Mapping Engine for Extreme-edge Accelerators}

\author{\IEEEauthorblockN{Davide Nadalini\orcidlink{0000-0002-8003-7633}, Manuele Rusci\orcidlink{0000-0001-7458-4019}}
\IEEEauthorblockA{\textit{Processing Speech and Images (PSI), KU Leuven, Leuven, Belgium} \\
Emails: \{davide.nadalini, manuele.rusci\}@kuleuven.be}}

\maketitle

\begin{abstract}
Current deployment frameworks for extreme-edge hardware accelerators generate mapping schedules tailored to fixed Deep Neural Network (DNN) architectures and input dimensions. 
Unfortunately, these approaches cannot support the runtime computational variability of emerging adaptive AI applications, where tensor shapes and operator parameters change dynamically. 
To address this challenge, we present Edge Dynamic Mapper (EDMA), a lightweight on-device mapping engine that generates execution schedules for dynamic DNN operators on extreme-edge accelerators. 
Given runtime tensor dimensions, EDMA first determines a memory-feasible main tile with a throughput-driven greedy search guided by a learned cost model, occupying only \SI{116}{\byte} of memory. 
In a second stage, the engine optimizes tile order to maximize data reuse and minimize memory transfers. 
We evaluate EDMA on an extreme-edge platform comprising an 8-core RISC-V accelerator with \SI{256}{\kilo \byte} of scratchpad memory.
Across convolutional workloads, EDMA identifies schedules with throughput comparable to exhaustive and state-of-the-art search methods while requiring $6$--$12\times$ fewer schedule evaluations.
On end-to-end dynamic DNN inference, it outperforms state-of-the-art dynamic mappers by $1.65$--$5.81\times$ while remaining within $10.9\%$ of static deployments, incurring only $4.3\%$ runtime overhead.
\end{abstract}


%%%%%%%%%%%%%%%%%%%%%%%%%%%%%%%%%%
%%%%%%%%%% INTRODUCTION %%%%%%%%%%
%%%%%%%%%%%%%%%%%%%%%%%%%%%%%%%%%%

\section{Introduction}

% 
\begin{comment}

\end{comment}

% \begin{comment}

Recent adaptive Artificial Intelligence (AI) algorithms targeting extreme-edge embedded systems (i.e., resource-constrained near-sensor platforms) can adjust their computational requirements at runtime to satisfy the varying latency, energy, or accuracy constraints~\cite{ma2025toward,motetti2024adaptive}. 
Among these approaches, Deep Neural Networks (DNNs) can dynamically change the resolution of their input data, for example by resizing input images, thereby scaling the computational workload approximately quadratically with the input dimensions.

Unfortunately, current software deployment toolchains~\cite{david2021tensorflow,hamdi2025match,scherer2024deeploy} are not designed to support such dynamic behavior on modern heterogeneous extreme-edge platforms, which typically combine general-purpose processors with hardware accelerators featuring tightly-coupled scratchpad memories.
%Existing deployment approaches require tensor shapes and layer dimensions to be known before deployment, enabling the generation of a static execution graph and the offline optimization to maximize execution throughput. 
Existing deployment approaches require tensor shapes and layer dimensions to be known at compile time, allowing a DNN to be transformed into a static execution graph whose mapping and scheduling are optimized offline for maximum throughput.
These optimizations include \textit{spatial mapping}, which assigns the workload, i.e. the graph operators, to the available compute resources, and \textit{temporal mapping}, which determines how the operators are tiled and scheduled on the accelerator under memory constraints (generally up to a few \si{\mega\byte} of on-chip main memory and $<$\SI{0.5}{\mega\byte} of scratchpad memory). 
The generated schedules remain however tightly coupled to the compile-time characteristics of the network and can only be applied to predefined input shapes and layer configurations.

To support dynamic workloads, prior work for extreme-edge systems anticipates runtime variations by generating offline scheduling solutions for a finite set of input resolutions~\cite{bompani2026mr2}. 
While effective for a limited number of operating points, this approach restricts execution to configurations known at deployment time and increases code size proportionally to the number of supported schedules. 
Conversely, dynamic execution support has been demonstrated on high-performance platforms such as embedded GPUs~\cite{shen2021nimble,zhu2021disc,liu2022veltair,zheng2022dietcode,mu2023haotuner,yu2024optimizing,zhou2025sample,kang2026dygen,zhou2026adaptive}, which can select among large pre-compiled schedule repositories or use full compiler/runtime stacks such as TVM.
However, these approaches require an amount of memory and computational resources that exceed those of extreme-edge devices by more than three orders of magnitude.
% However, these approaches' memory and computational resources requirements exceed those of extreme-edge devices by more than three orders of magnitude.
%Thus, no principled solution currently exists for dynamically generating optimized execution schedules directly on-device within the stringent resource constraints of extreme-edge systems.
Thus, efficient runtime generation of optimized execution schedules directly on-device remains an open challenge.

To bridge this gap, we present Edge Dynamic Mapper (EDMA), the first on-device mapping engine that generates optimized execution schedules at runtime for dynamic-shape DNNs executing on extreme-edge accelerators. 
Given an operator and its runtime tensor dimensions, EDMA determines a memory-feasible tile shape and concurrently generates a double-buffered tiling schedule for software-based parametric micro-kernels running on the hardware accelerator. 
The runtime mapping is formulated as a lightweight search problem that can be solved entirely on-device. % using the platform host CPU. 
First, the engine constructs the main tile shape with a throughput-driven greedy search guided by a learned cost model. 
The proposed cost model occupies only 116~B and is trained to predict the throughput of candidate micro-kernel configurations. 
% removed for the space!
%Starting from the smallest spatial mapping configuration, EDMA progressively expands the tilable dimensions, selecting at each step the expansion that yields the largest predicted throughput improvement, until the available memory capacity is reached. 
Once the main tile dimensions have been determined, EDMA derives a temporal tile ordering that minimizes data transfers throughout the schedule between the on-chip main memory and the accelerator scratchpad memory. 
%Finally, it generates the metadata required to configure the corresponding operator-specific parametric micro-kernels, enabling the efficient execution of all tiles in the generated schedule.

This work makes the following contributions:
\begin{itemize}
    \item We present \textbf{EDMA}\footnote{\textcolor{black}{\url{https://github.com/Smart-Digital-Systems-KU-Leuven/EDMA-Edge-Dynamic-Mapper}}}, the first on-device mapping engine for dynamic-shape DNNs targeting extreme-edge accelerators;
    
    \item We formulate runtime mapping as a lightweight search problem and introduce a throughput-driven greedy scheduling strategy, guided by a memory-efficient learned cost model; %that predicts throughput variations as tile sizes are progressively constructed;

    \item We realize an embedded EDMA embodiment for on-device DNN dynamic mapping. 
%    that generates compact scheduling metadata for operator-specific parametric micro-kernels.
\end{itemize}

% We extensively evaluate EDMA on a target platform comprising an 8-core RISC-V accelerator equipped with \SI{256}{\kilo\byte} of tightly coupled scratchpad memory, and up to \SI{8}{\mega\byte} of main memory.
% Across convolutional workloads, the kernel configurations generated by EDMA achieve throughput comparable to schedules identified by exhaustive grid search while requiring up to $6\times$ fewer evaluations, and match the performance of schedules produced offline by state-of-the-art deployment frameworks~\cite{hamdi2025match}, while reducing the search cost by $2$--$12\times$.

We extensively evaluate EDMA on a target platform comprising an 8-core RISC-V accelerator equipped with \SI{256}{\kilo\byte} of tightly coupled scratchpad memory, and up to \SI{8}{\mega\byte} of main memory.
Across convolutional workloads, the kernel configurations generated by EDMA achieve throughput comparable to schedules identified by exhaustive grid search while requiring $6\times$ fewer evaluations, and match the performance of schedules produced by state-of-the-art search methods for static deployment~\cite{symons2021loma}, while reducing the search cost by $2$--$12\times$.
% 
% --> removed to save space ---
%These results are enabled by EDMA's learned cost model, which achieves scheduling quality comparable to MLP-based alternatives requiring at least $4.4\times$ more storage and $3.9\times$ more computation. Furthermore, EDMA effectively identifies transfer-efficient execution orders, reducing total memory traffic by up to $18\%$ across complete schedules. 
%On end-to-end MobileNetV2~\cite{sandler2018mobilenetv2} and ResNet18~\cite{he2016deep} inference, EDMA delivers $1.65$--$5.81\times$ faster schedules over state-of-the-art dynamic mappers originally developed for GPU devices~\cite{kang2026dygen,yu2024optimizing}, also approaching the performance of statically compiled schedules~\cite{hamdi2025match}.
On end-to-end MobileNetV2~\cite{sandler2018mobilenetv2} and ResNet18~\cite{he2016deep} inference, EDMA delivers $1.65$--$5.81\times$ faster execution than state-of-the-art dynamic mappers originally developed for GPU platforms~\cite{kang2026dygen,yu2024optimizing}, while remaining within $10.9\%$ of statically compiled schedules~\cite{hamdi2025match}.
At an operating frequency of 360~MHz, our EDMA engine, running on a single RISC-V core, enables full configuration and execution of dynamic end-to-end DNNs on the accelerator, while incurring an average runtime overhead of only $4.3\%$ compared to a full inference.

\section{Related Work}

\begin{figure}[t]
    \centering
    \includegraphics[width=\linewidth]{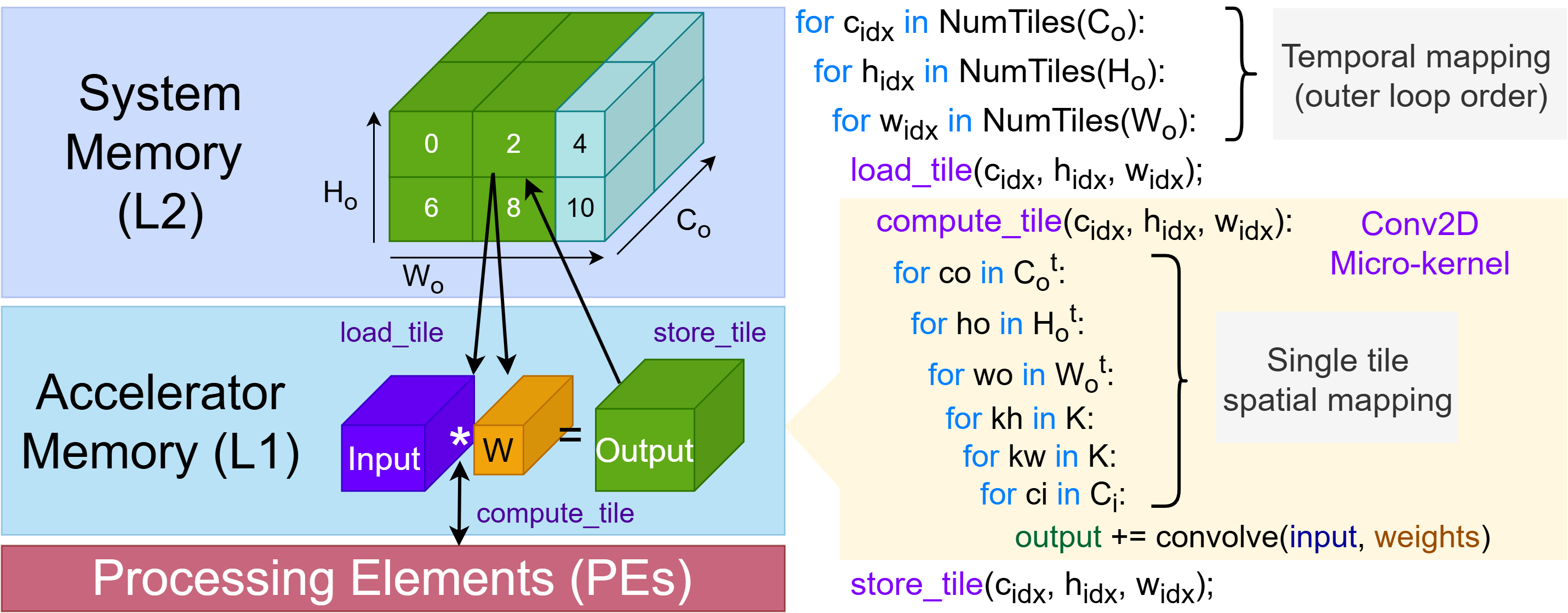}
    \caption{
    Spatial and temporal mapping of a tiled Conv2D layer.
    The micro-kernel defines the spatial mapping of each L1-stored tile, while the outer loop order determines the  temporal tile sequence and data reuse across tiles. % \textcolor{red}{check with text!!}
    }
    \label{fig:system_and_loops}
\end{figure}

\begin{figure*}[t]
    \centering
    \includegraphics[width=\textwidth]{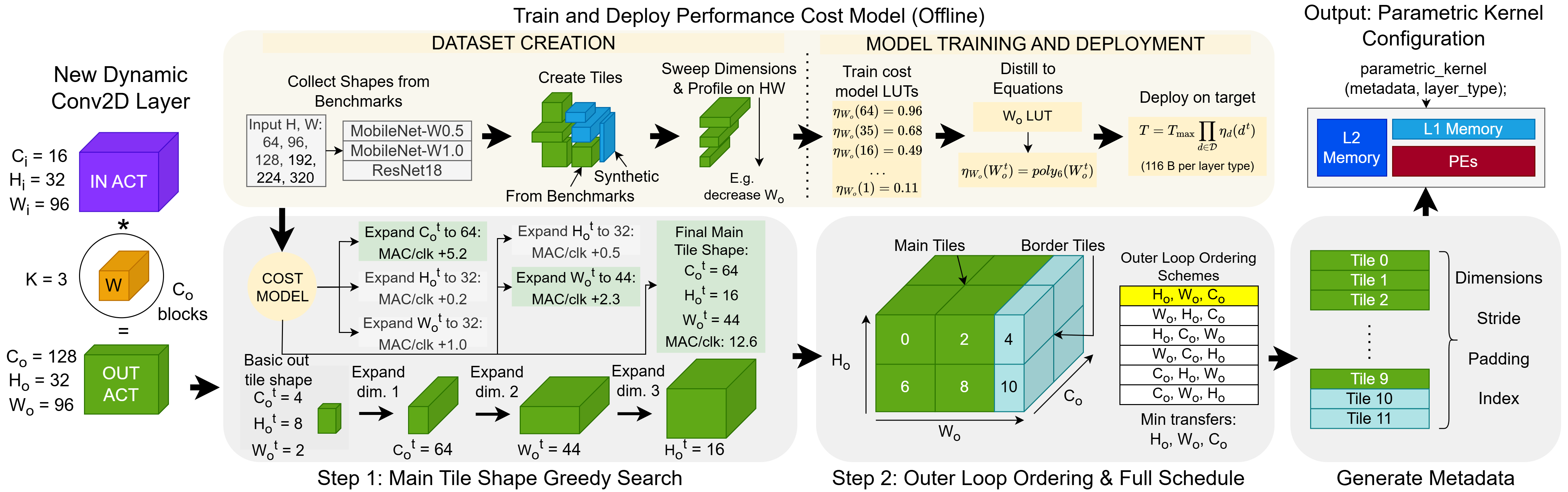}
    \caption{
    Overview of EDMA for a Conv2D layer.
    Offline, a throughput cost model is trained from profiled $C_i$, $C_o$, $H_o$, and $W_o$ sweeps and is distilled into lightweight polynomial equations.
    At runtime, EDMA (Step~1) greedily constructs the main tile, (Step~2) derives the complete tiling schedule and selects the outer loop ordering minimizing L2--L1 transfers, thus generates the per-tile metadata used to configure and execute parametric kernels.
    }
    \label{fig:system_arch}
\end{figure*}

Current deployment frameworks for extreme-edge hardware accelerators operate offline and target statically defined DNNs with fixed input shapes and layer dimensions~\cite{david2021tensorflow}. 
Among these approaches, Deeploy~\cite{scherer2024deeploy} formulates temporal mapping as a memory-aware bin-packing problem to maximize memory utilization and buffer reuse, while MATCH relies on ZigZag~\cite{mei2021zigzag} and its Loop-Order based Memory Allocation (LOMA) engine~\cite{symons2021loma}. 
Given the dimensions of an operator, LOMA systematically explores candidate tiling schedules by factorizing full loop sizes and enumerating alternative outer loop orderings, selecting the configuration that minimizes latency and energy according to an analytical cost model. 
Unlike LOMA-based approaches, which achieve high-quality mappings through extensive offline exploration, EDMA is designed to operate under extreme-edge resource constraints, generating optimized schedules directly on-device with a lightweight search algorithm and a compact learned cost model.

Existing approaches to dynamic-shape DNN execution primarily target high-performance platforms such as high-end CPUs and GPUs~\cite{yu2024optimizing,zheng2022dietcode,zhou2025sample,zhou2026adaptive,zhu2021disc,mu2023haotuner,liu2022veltair,shen2021nimble,kang2026dygen}. 
A first class of methods supports dynamic execution through the composition of pre-generated kernels that already incorporate a predefined tiling schedule~\cite{zheng2022dietcode,yu2024optimizing,zhou2026adaptive}. 
DietCode~\cite{zheng2022dietcode} constructs a shape-generic search space in which each candidate implementation corresponds to a fixed-size kernel that can be repeatedly invoked to cover arbitrary tensor dimensions. 
An offline search identifies high-performance kernels, while runtime dispatch relies on a decision tree coupled with boundary padding to accommodate shape mismatches. 
Similarly, MikPoly~\cite{yu2024optimizing} generates and autotunes a library of fixed-size kernels offline, profiling each implementation to construct a runtime cost model. 
Given a dynamic operator shape, the workload is partitioned according to predefined polymerization patterns and executed through a composition of selected kernels. 
% removed to save space!
%AdaptCore~\cite{zhou2026adaptive} follows a similar offline-selection and online-dispatch strategy, pre-compiling implementations for a wide set of tile configurations and selecting the most suitable one at runtime. 
While effective, these techniques require storing multiple pre-generated kernels, increasing code size and memory footprint while potentially incurring performance losses due to padding and full layer shape approximation. 
% removed to save space!
%In contrast, EDMA relies on a single parametric kernel per operator type, embedding a generic micro-kernel implementation, and dynamically generates the scheduling metadata required to configure it for previously unseen tensor dimensions.

A second class of methods constructs shape-specific schedules from configurable operator kernel templates. 
Helix~\cite{zhou2025sample} builds a hierarchical kernel representation whose configuration is selected at runtime from models generated offline. 
More closely related to our work, DyGen~\cite{kang2026dygen} eliminates runtime search by learning a direct mapping from operator shapes to scheduling parameters. 
The learned cost model is compressed into a set of polynomial functions that predict the configuration of a dynamic operator, which is then compiled through a TVM-based just-in-time compilation flow. 
Like DyGen, EDMA generates shape-specific schedules from runtime tensor dimensions. 
However, rather than relying on JIT compilation and resource-intensive software infrastructure, EDMA directly configures parametric micro-kernels through a lightweight search procedure guided by a compact learned cost model. %, enabling deployment under the stringent memory and computational constraints of extreme-edge accelerators.

\section{Edge Dynamic Mapper}
\label{sec:edge_dynamapper}

EDMA is an on-device mapping engine for extreme-edge accelerators. 
We target a generic system architecture shown in Fig.~\ref{fig:system_and_loops} (left), comprising a hardware accelerator with a tightly coupled scratchpad accelerator memory (denoted as L1) and a larger system memory (L2) storing the complete operator tensors~\cite{prasad2024siracusa}.
% \textcolor{red}{[REFS to ARCHIs]}. 
Since the runtime memory of a DNN layer typically exceeds the L1 capacity, tensors must be partitioned into tiles that are transferred from L2 to L1 and processed by accelerator-specific parametric micro-kernels. 

Fig.~\ref{fig:system_and_loops} (right) illustrates this process for a convolution operator represented as a nested-loop computation. 
EDMA tiles the full output dimensions, namely $C_o$, $H_o$, and $W_o$, producing tiles of size $C_o^t$, $H_o^t$, and $W_o^t$ that are executed by the underlying micro-kernel. 
Thus, given the operator dimensions and the available memory size, our engine sequentially determines the tile dimensions and the outer loop order that minimizes execution latency. 
While tile dimensions affect micro-kernel throughput and memory occupancy, loop ordering governs L2-L1 data movement and the reuse of inputs, weights, and outputs across tiles.

\subsection{Search Engine}
Fig.~\ref{fig:system_arch} provides an overview of EDMA. 
To enable efficient on-device schedule generation, EDMA decomposes the mapping problem into two stages. 
In Step~1 (\textit{Main Tile Search} in the figure), EDMA identifies a high-throughput main tile shape through a greedy search guided by a lightweight offline-trained cost model. 
The search determines the largest memory-feasible values of $C_o^t$, $H_o^t$, and $W_o^t$, while $C_i$ and $K$ retain their full-layer dimensions to avoid inter-tile accumulations. 

Starting from the minimum tile supported by the micro-kernel (e.g., $C_o^t=4$, $H_o^t=8$, and $W_o^t=2$ in Fig.~\ref{fig:system_arch}), the search iteratively expands one dimension at a time, setting it to the largest multiple of the minimum tile size on such dimension, respecting the L1 buffer memory size constraint. 
At each iteration, EDMA evaluates the memory-feasible expansions of the remaining dimensions and selects the one yielding the largest predicted throughput improvement. 
The process continues until all dimensions have been explored, producing the final main tile. 
Border tiles are ignored at this stage and generated during the next one. 

Given the selected main tile, Step~2  (\textit{Loop Ordering}) generates the complete tiling schedule, including border tiles, by evaluating the $3!=6$ loop-order permutations of $C_o$, $H_o$, and $W_o$. 
For each ordering, EDMA analytically estimates the corresponding L2-L1 traffic and selects the schedule that minimizes data movement. 
Finally, the resulting schedule is encoded as compact metadata consumed by the operator-specific parametric kernel at runtime (\textit{Generate Metadata}).

\subsection{Learned Cost Model}
\label{sec:offline-component}

% \textcolor{red}{Qua non è chiaro perchè appare anche Ci se non lo tiliamo: è da dire che è perchè la basic tile shape non comprende Ci, visto che quello può cambiare da layer a layer, visto che è settato a full layer dimension!!}

The cost model is EDMA's only offline-trained component. 
% Rather than predicting absolute tile throughput, it estimates how throughput varies with tile dimensions, matching the requirements of the greedy search.
For a tile of size $(C_i^t,C_o^t,H_o^t,W_o^t)$, throughput is predicted as:
\begin{equation} 
T = T_{\max} \prod_{d \in \mathcal{D}} \eta_d(d^t),
\qquad
\mathcal{D}=\{C_i,C_o,H_o,W_o\},
\label{eq:cost_model_new} 
\end{equation} 
where $T_{\max}$ is the maximum measured throughput for the considered operator type and $\eta_d(d^t)\in[0,1]$ is the throughput-scaling factor associated with dimension $d$, which expresses the performance degradation, due to the tile shape, with respect to $T_{\max}$. 
Throughput is expressed in multiply-accumulate operations per cycle (MAC/clk).
The multiplicative formulation captures the fact that poor utilization along one dimension, e.g., due to insufficient SIMD utilization or parallelism, cannot generally be compensated by enlarging the others.
We omit the filter size $K$, whose impact on throughput was found to be negligible.

Every $\eta_d(d^t)$ function maps a tile-dimension value (e.g., $d^t=W_o^t=64$) to its corresponding throughput-scaling value and is learned through a data-driven process.
For this, we collect a dataset of representative tile shapes from ResNet18 and MobileNetV2, then augmented with synthetic configurations. 
For each tile, we generate four profiling sweeps (one for each among $C_i^t, C_o^t, H_o^t, W_o^t$), where the selected dimension is progressively reduced over 15 values while all others are kept constant. 
Such sweeps are profiled on hardware using the target micro-kernel.

% Every $\eta_d(d^t)$ is learned as a lookup table (LUT) covering all dimension values seen during profiling, and is then approximated with a polynomial model.
The $\eta_d(d^t)$ functions are learned as lookup tables (LUTs) covering all dimension values seen during profiling and then approximated by a polynomial model.
Consider a sweep along $W_o$.
Since the other dimensions remain unchanged, each pair of measurements provides a constraint on $\eta_{W_o}(\cdot)$:
\begin{equation} 
\ln \eta_{W_o}(W_o^{\mathrm{sweep}})
-
\ln \eta_{W_o}(W_o^{\mathrm{init}})
=
\ln\left(T_{\mathrm{sweep}} / {T_{\mathrm{init}}} \right),
\label{eq:sweep-performance-ln}
\end{equation}
where $T_{\mathrm{init}}$ and $T_{\mathrm{sweep}}$ are the measured throughputs of the reference and swept configurations.
The logarithm converts the multiplicative model (Eq.~\ref{eq:cost_model_new}) into a linear system whose unknowns are the LUT entries of $\eta_{W_o}(\cdot)$.
Aggregating all sweep constraints and solving the system with regularized least squares yields the LUT values that best describe the measured throughput variations.
The same procedure is independently applied to $C_i^t$, $C_o^t$, and $H_o^t$.

To reduce storage cost and support unseen tile dimensions, each LUT is then approximated by a sixth-degree polynomial, which reduces the deployed model to a set of coefficients $\alpha_{d,k}$ for a total memory footprint of only \SI{116}{bytes} per layer type:
\begin{equation}
\eta_d(d^t) =
\operatorname{clip}
\left(
\exp\left[
\sum_{k=0}^{6}
\alpha_{d,k}(\log_2 d^t)^k
\right],
0,1
\right).
\end{equation}
At runtime, EDMA evaluates one polynomial per dimension and combines the resulting scaling factors according to Eq.~\ref{eq:cost_model_new}.

\section{Embedded Implementation}
\label{sec:implementation}

%We implement EDMA on a RISC-V edge platform inspired by the Siracusa architecture~\cite{prasad2024siracusa}. 
We implement EDMA on an extreme-edge platform~\cite{prasad2024siracusa} comprising an 8-core RISC-V accelerator that features 256~kB of local L1 scratchpad memory.
The accelerator cores implement the RV32IMFC-XpulpV3 ISA and support 4-way SIMD operations on INT8 data.
The system is equipped with a single-core RISC-V host processor with 8~MB of L2 memory, a size compatible with %commercial extreme-edge devices SRAM~\cite{alif_ensemble_e3,canaan_k210,infineon_psoc_edge_e84}.
a memory budget representative of contemporary commercial extreme-edge devices (e.g.,~\cite{alif_ensemble_e3}).
A dedicated DMA engine transfers data between L2 and L1, enabling communication-computation overlap through double buffering.
%We simulate the system using the behavioural GVSoC simulator~\cite{bruschi2021gvsoc}. 
Performance is evaluated using the GVSoC behavioral simulator~\cite{bruschi2021gvsoc}.

\begin{figure}[t]
\centering

\begin{tcolorbox}[
    enhanced,
    width=\columnwidth,
    colback=codebg,
    colframe=codeframe,
    boxrule=0.5pt,
    arc=3pt,
    left=3pt,
    right=3pt,
    top=3pt,
    bottom=3pt,
]

% ============================================================
% LEFT: PARAMETRIC KERNEL + EDMA RUNTIME
% ============================================================
\begin{minipage}[t]{0.64\linewidth}

\begin{lstlisting}[
    style=myCstyle,
    basicstyle=\ttfamily\fontsize{6.0}{7.2}\selectfont,
    frame=none,
    numbers=none,
    xleftmargin=0pt,
    xrightmargin=0pt,
    framexleftmargin=0pt,
    framexrightmargin=0pt,
    columns=fullflexible,
    keepspaces=true,
    escapeinside={(*@}{@*)},
    emph={pulp_nn_micro_kernel},
    emphstyle=\bfseries,
    morekeywords={EDMA_config_t,EDMA_input_t},
    aboveskip=0pt,
    belowskip=0pt
]
/* EDMA main function */
EDMA_config_t EDMA_engine
    (EDMA_input_t &full_layer, int layer_type, char data_type) {
        main_tile = find_main_tile(full_layer);
        full_schedule = find_loop_ordering(main_tile_shape);
        EDMA_config_t metadata = generate_metadata(full_schedule);
        return metadata;
}

/* Parametric kernel */
void parametric_kernel_conv2d_int8(EDMA_config_t *metadata) {
    // Main tiling loop
    for (int t = 0; t < metadata->numTiles; t++) {
        load_tile(metadata->tiles[t]);
        // launch micro-kernel
        pulp_nn_micro_kernel();
        store_tile(metadata->tiles[t]);
    }
}


/* Runtime mapping and execution */
void main() {
    EDMA_config_t (*@\bfseries\ttfamily metadata@*);
    // Generate mapping metadata
    (*@\bfseries\ttfamily metadata@*) = EDMA_engine(
        &full_layer_shapes_and_pointers,
        CONV2D,
        INT8
    ); (*@\tikzmarknode{edmaout}{}@*)
    // Execute generated schedule
    parametric_kernel_conv2d_int8(
        &(*@\bfseries\ttfamily metadata@*)); (*@\tikzmarknode{kernelin}{}@*)
}
\end{lstlisting}

\end{minipage}
\hfill
%
% ============================================================
% RIGHT: GENERATED METADATA
% ============================================================
\begin{minipage}[t]{0.33\linewidth}

\vspace{95pt}

\begin{tcolorbox}[
    enhanced,
    width=\linewidth,
    colback=white,
    colframe=gray!45,
    boxrule=0.45pt,
    arc=2pt,
    left=2pt,
    right=2pt,
    top=2pt,
    bottom=0pt,
    title={\scriptsize \textbf{metadata} (example)},
    fonttitle=\scriptsize,
    coltitle=black,
    colbacktitle=gray!10,
]

\begin{lstlisting}[
    style=myCstyle,
    basicstyle=\ttfamily\fontsize{4.2}{5.0}\selectfont,
    frame=none,
    numbers=none,
    xleftmargin=0pt,
    xrightmargin=0pt,
    framexleftmargin=0pt,
    framexrightmargin=0pt,
    columns=fullflexible,
    keepspaces=true,
    escapeinside={(*@}{@*)},
    morekeywords={EDMA_config_t,EDMA_input_t},
    aboveskip=0pt,
    belowskip=0pt
]
/* Tile count */
numTiles = 4;

/* Tile shapes */
tileHi = {32,32,32,32};
tileWi = {11,12,12, 3};
tileCi = {32,32,32,32};
tileHo = {32,32,32,32};
tileWo = {10,10,10, 2};
tileCo =
    {128,128,128,128};

/* Padding */
tilepadL = {1,0,0,0};
tilepadR = {0,0,0,1};
tilepadU = {1,1,1,1};
tilepadD = {1,1,1,1};

(*@\tikzmarknode{metain}{}@*)/* L2 offsets */
inOffset =
    {0,288,608,928};
weightOffset = {0,0,0,0};
biasOffset = {0,0,0,0};
(*@\tikzmarknode{metaout}{}@*)outOffset =
    {0,1280,2560,3840};
\end{lstlisting}

\end{tcolorbox}

\end{minipage}

\end{tcolorbox}

\caption{
EDMA implementation pseudo-code for an INT8 Conv2D layer. 
Given the runtime layer configuration, EDMA generates compact tile metadata that parameterize a single operator-specific kernel.
%EDMA implementation for an INT8 Conv2D layer.
%For the dynamic layer, the EDMA engine generates the tile metadata,
%stored as C arrays and requiring 56~bytes per tile.
%The resulting metadata configures a single parametric kernel, which overlaps with
%micro-kernel computation (using PULP-NN~\cite{garofalo2020pulp})
%and L2--L1 data loading with double buffering (not shown in this pseudo-code for clarity). 
}
\label{fig:edma_implementation}

\end{figure}

Fig.~\ref{fig:edma_implementation} illustrates how EDMA configures the execution of dynamic DNN layers at runtime. 
The engine, which is entirely implemented in \texttt{C}, consumes full tensor shapes and pointers, operator type, and data type, and produces the metadata used by the corresponding parametric kernel to execute the generated schedule.
The generated schedule is stored as an array of \texttt{EDMA\_config\_t} descriptors, each occupying \SI{56}{\byte} and encoding tile dimensions, padding parameters, and L2 tensor offsets. 
%Each descriptor occupies 56~bytes and is used to configure the corresponding operator-specific parametric kernel. 
Following Deeploy~\cite{scherer2024deeploy}, we flatten the outer tiling loops into a single loop over the generated metadata. 
As a result, the temporal schedule is entirely encoded by metadata ordering, allowing EDMA to modify the loop ordering at runtime without changing the kernel code.
The metadata order also controls data reuse: input and weight tiles are transferred only when their L2 offsets differ from those of the previous tile, otherwise the data are reused directly from L1. 

The parametric kernels invoke optimized PULP-NN micro-kernels~\cite{garofalo2020pulp} for standard and pointwise convolutions, exploiting 8-core parallelism, SIMD instructions, and loop unrolling. 
Since PULP-NN does not provide a native HWC depthwise-convolution kernel, we implement a compatible HWC version that integrates seamlessly with EDMA.

\section{Experimental Results}

\subsection{Search Engine}

\begin{figure}[t]
    \centering
    \includegraphics[width=\linewidth]{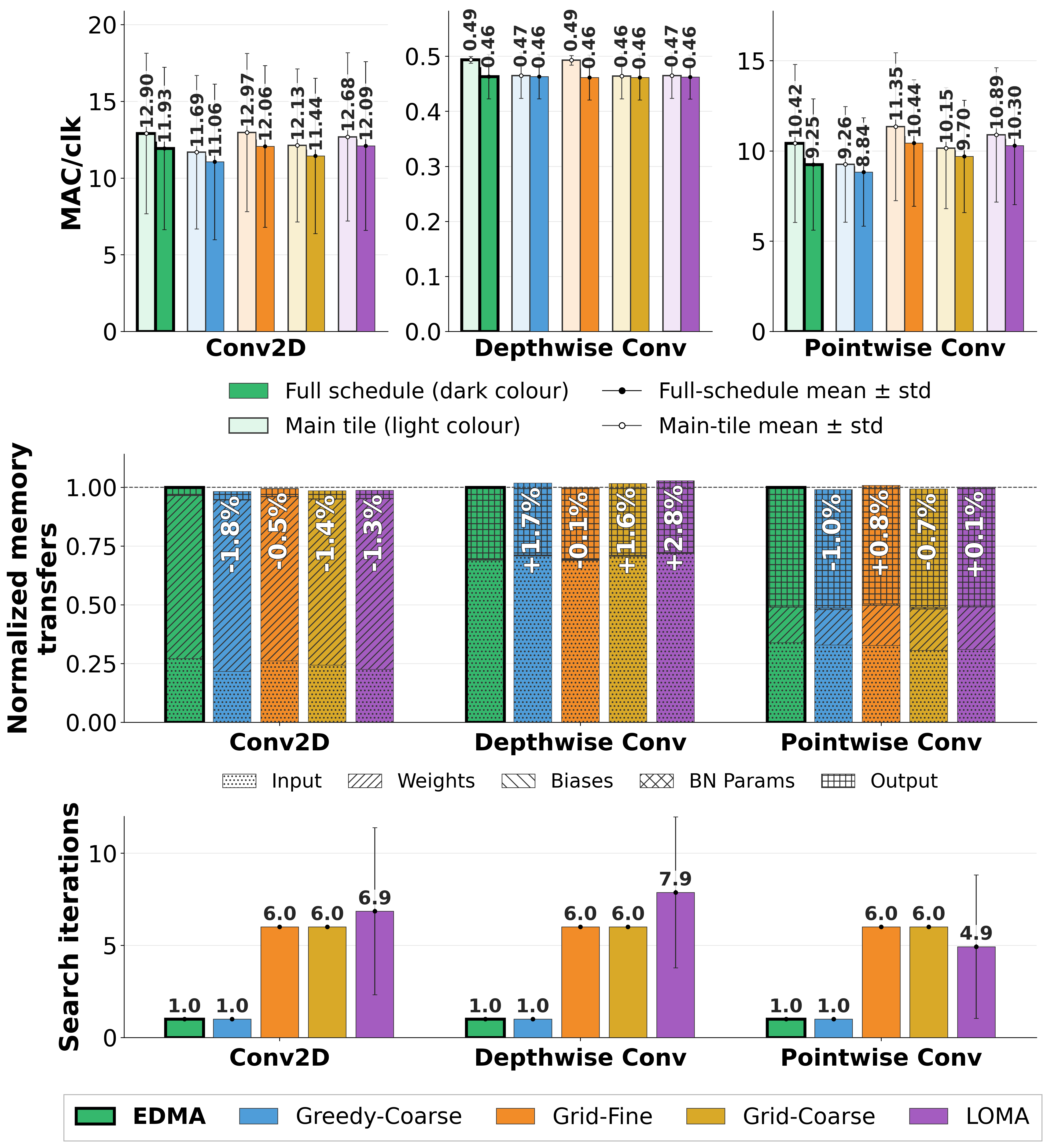}
    \caption{Comparison of tiling search strategies across different operators. Top: main-tile and full-schedule throughput. Middle: memory transfers, normalized to EDMA. Bottom: average number of search iterations per layer.
    }
    \label{fig:ablation_search_methods}
\end{figure}

We first evaluate the impact of EDMA's main-tile search strategy (Step~1) on the performance of complete execution schedules. 
The analysis considers 8-bit Conv2D, Depthwise Convolution, and Pointwise Convolution layers extracted from MobileNetV2 and ResNet18 DNNs. 
We compare EDMA against alternative search strategies spanning different exploration granularities. 
Differently from our fine-grained greedy expansion policy, Greedy-Coarse restricts the search to progressively halved full-layer dimensions. 
Grid-Fine and Grid-Coarse exhaustively evaluate all six possible axis-expansion orders under the same expansion policies as EDMA and Greedy-Coarse, respectively. 
Finally, LOMA~\cite{symons2021loma} generates tile shapes by combining up to 15 Loop Prime Factors (LPFs), i.e., integer divisors of the layer dimensions along the tilable axes.
To isolate the effect of the main-tile search procedure, all methods use our cost model, temporal tile ordering strategy, and metadata generation stages. 
For each search strategy, the generated schedules are profiled on the target platform.
% using a system-level simulator~\cite{bruschi2021gvsoc}. 

Fig.~\ref{fig:ablation_search_methods} reports: (top) the achieved throughput, expressed in MAC/cycle, for both the selected micro-kernel configuration and the resulting tiled implementation (denoted as \emph{full schedule}); (middle) the total memory transfers induced by the temporal scheduling, normalized to EDMA; and (bottom) the number of scheduling evaluations required by each search strategy. 
Our experiments show that EDMA's greedy search represents an effective performance-cost trade-off, achieving near-optimal throughput while reducing the number of schedule evaluations by $6\times$ compared to grid search and by $2$-$12\times$ compared to LOMA.
Despite selecting different tile geometries, all methods exhibit similar data-movement costs, with total L1-L2 transfers remaining within approximately $3\%$ of EDMA across all operator types.

For Conv2D, LOMA achieves the highest full-schedule throughput ($12.09$~MAC/clk), while EDMA remains within $1.3\%$ ($11.93$~MAC/clk) at a $3$-$12\times$ lower search cost. 
Interestingly, EDMA selects slightly faster main tiles ($12.90$ vs. $12.68$~MAC/clk), but LOMA recovers the gap through more regular tiling, retaining $94.0\%$ of its main-tile throughput versus $90.8\%$ for EDMA. 
This regularity minimizes border tiles, which are absent in $94\%$ of layers for LOMA compared to $29.9\%$ for EDMA. 
Moreover, Grid-Fine improves over EDMA by only $0.5\%$ despite exploring all six axis permutations. 

For depthwise convolutions, EDMA and Greedy-Coarse achieve the highest full-schedule throughput ($0.46$~MAC/clk). 
EDMA selects the same tile as Grid-Fine in $96\%$ of layers, indicating that exhaustive permutation exploration provides little benefit to this operator. 
Although LOMA identifies slower main tiles ($0.47$ versus $0.49$~MAC/clk for EDMA), its regular factorizations eliminate border tiles and preserve full-schedule performance. 
Consequently, EDMA matches the best throughput, while requiring $4$-$12\times$ fewer search steps than LOMA. 
Pointwise convolutions are the only operator for which exhaustive search provides a clear advantage. 
%Grid-Fine achieves the highest full-schedule throughput ($10.44$~MAC/clk), followed by LOMA ($10.30$~MAC/clk), while EDMA reaches $9.25$~MAC/clk.  
Unlike the other operators, Grid-Fine selects a different tile than EDMA for all 71 layers, typically preserving $H_o$, yielding faster main tiles ($11.35$ versus $10.42$~MAC/clk) and fewer output tiles (median 6 versus 8).

\subsection{Cost Model}

\begin{table}[t]
    \centering
    \caption{EDMA's greedy search with different cost models.
    %(prediction error reported as MAE/RMSE). 
    }
    \label{tab:cost_model_comparison}

    \fontsize{7.5}{8.5}\selectfont
    \setlength{\tabcolsep}{2.0pt}
    \renewcommand{\arraystretch}{0.98}

    \begin{tabular*}{\columnwidth}{
        @{}c@{\hspace{3pt}}
        l
        @{\extracolsep{\fill}}
        ccc@{}
    }
        \toprule

        &
        \textbf{Metric}
        & \textbf{Ours}
        & \textbf{MLP-Small}
        & \textbf{MLP-Large}
        \\

        \midrule

        % -------------------------------------------------
        % Cost Model
        % -------------------------------------------------
        \multirow{2}{*}{%
            \rotatebox[origin=c]{90}{%
                \shortstack{\textbf{Cost}\\[-1pt]\textbf{Model}}
            }%
        }
        & \rule[-1.8ex]{0pt}{3.6ex}Storage [B] $\downarrow$
        & 116
        & 516
        & 18692
        \\

        & \rule[-1.8ex]{0pt}{3.6ex}Compute [FLOPs] $\downarrow$
        & 60
        & 236
        & 9100
        \\

        \midrule

        % -------------------------------------------------
        % Conv2D
        % -------------------------------------------------
        \multirow{4}{*}{%
            \rotatebox[origin=c]{90}{\textbf{Conv2D}}
        }
        & MAE / RMSE [MAC/clk] $\downarrow$
        & 2.76 / 3.42
        & 2.78 / 3.43
        & 1.47 / 2.13
        \\

        & Main Tile [MAC/clk] $\uparrow$
        & \textbf{12.91 $\pm$ 5.23}
        & 12.27 $\pm$ 6.25
        & 12.26 $\pm$ 6.38
        \\

        & Full Sched. [MAC/clk] $\uparrow$
        & \textbf{11.93 $\pm$ 5.30}
        & 11.51 $\pm$ 5.99
        & 11.45 $\pm$ 6.14
        \\

        & Norm. Mem. Tr. $\downarrow$
        & \textbf{1.00$\times$}
        & 1.14$\times$
        & 1.13$\times$
        \\

        \midrule

        % -------------------------------------------------
        % Depthwise
        % -------------------------------------------------
        \multirow{4}{*}{%
            \rotatebox[origin=c]{90}{\textbf{Depthwise}}
        }
        & MAE / RMSE [MAC/clk] $\downarrow$
        & 0.05 / 0.06
        & 0.04 / 0.05
        & 0.04 / 0.05
        \\

        & Main Tile [MAC/clk] $\uparrow$
        & \textbf{0.49 $\pm$ 0.01}
        & \textbf{0.49 $\pm$ 0.01}
        & \textbf{0.49 $\pm$ 0.01}
        \\

        & Full Sched. [MAC/clk] $\uparrow$
        & 0.44 $\pm$ 0.04
        & \textbf{0.46 $\pm$ 0.04}
        & \textbf{0.46 $\pm$ 0.04}
        \\

        & Norm. Mem. Tr. $\downarrow$
        & \textbf{1.00$\times$}
        & 1.18$\times$
        & 1.18$\times$
        \\

        \midrule

        % -------------------------------------------------
        % Pointwise
        % -------------------------------------------------
        \multirow{4}{*}{%
            \rotatebox[origin=c]{90}{\textbf{Pointwise}}
        }
        & MAE / RMSE [MAC/clk] $\downarrow$
        & 1.24 / 1.61
        & 1.50 / 1.94
        & 0.73 / 1.03
        \\

        & Main Tile [MAC/clk] $\uparrow$
        & 10.42 $\pm$ 4.38
        & \textbf{11.06 $\pm$ 4.03}
        & 10.73 $\pm$ 4.33
        \\

        & Full Sched. [MAC/clk] $\uparrow$
        & 9.25 $\pm$ 3.63
        & \textbf{10.11 $\pm$ 3.41}
        & 9.68 $\pm$ 3.73
        \\

        & Norm. Mem. Tr. $\downarrow$
        & \textbf{1.00$\times$}
        & 1.02$\times$
        & 1.02$\times$
        \\

        \bottomrule
    \end{tabular*}
\end{table}

\begin{figure*}[t]
    \centering
    \includegraphics[width=\linewidth]{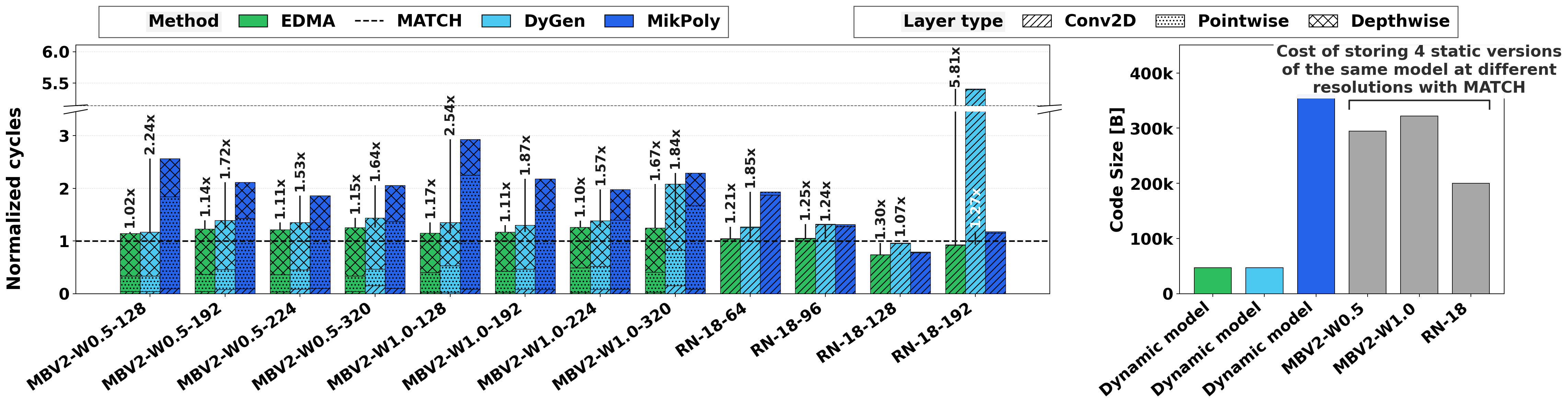}
    \caption{Left: End-to-end execution latency normalized to the statically compiled MATCH implementation. 
    Right: Code size comparison of EDMA, DyGen, and MikPoly, whose binaries support all evaluated models. For MATCH, the reported code size includes the four statically compiled benchmark resolutions.
    %\textcolor{red}{toglierei la sottolineatura nella legenda perche si confonde con MATCH, nel grafico di dx: possiamo sostituire Fixed Cost: Dynamic model}
    }
    \label{fig:sota_comparison_latency}
\end{figure*}

Table~\ref{tab:cost_model_comparison} compares the throughput and memory transfers of schedules generated by our cost model against those obtained with two larger multi-layer perceptrons (MLP-Small and MLP-Large), which require $4.4\times$ and $161\times$ more storage, respectively, and are trained on the same dataset to predict the absolute throughput of candidate tile shapes.
The results show that the higher prediction accuracy achieved by the MLPs, as measured by the MAE and RMSE metrics reported in the table, does not necessarily translate into higher-quality schedules. 
This suggests that effective schedule generation depends not only on accurately estimating throughput, but also on capturing the performance trends that guide the search process toward high-performing tile configurations.

For Conv2D, our cost model generates schedules that outperform MLP-Small and MLP-Large by $3.6\%$ and $4.1\%$, respectively, while reducing memory transfers by $14\%$ and $13\%$. 
Although the MLPs achieve lower MAE and RMSE when predicting micro-kernel throughput, they tend to preserve $H_o$ while more aggressively tiling $W_o$. 
The resulting increase in overlap between adjacent input regions raises L2-L1 traffic and ultimately outweighs the savings in weight transfers.
For depthwise convolutions, the MLP-based models achieve slightly higher full-schedule throughput ($0.46$ versus $0.44$~MAC/clk), although their main-tile performance is nearly identical to that of our cost model. 
This difference arises from the selected tile geometries: while our model favors channel tiling and preserves $W_o$, the MLPs typically preserve $C_o$ and tile $W_o$ more aggressively. 
The latter reduces border-tile overhead but sacrifices spatial reuse, increasing data transfers by up to $18\%$ on average.

Conversely, for pointwise convolutions, both MLPs outperform our cost model, with MLP-Small and MLP-Large improving full-schedule throughput by $9.3\%$ and $4.6\%$, respectively. 
The MLPs achieve this gain by favoring wider spatial tiles and more aggressive partitioning of $C_o$. 
% Because pointwise convolutions do not incur spatial halo overlap, 
Because pointwise convolutions do not feature input activation spatial overlap, larger $W_o$ tiles improve HWC kernel efficiency without the input-reuse penalties observed in Conv2D and depthwise convolutions. 
This throughput gain comes at the cost of reduced weight reuse, increasing total memory transfers by approximately $2\%$.

\subsection{Comparison with the State-of-the-art}

We compare EDMA against two state-of-the-art dynamic mapping approaches, DyGen~\cite{kang2026dygen} and MikPoly~\cite{yu2024optimizing}, as well as against the static schedules generated by MATCH~\cite{hamdi2025match}. 
Since neither DyGen nor MikPoly targets extreme-edge accelerators, we implement both methodologies on our platform for a fair comparison\footnote{Open-source implementations are not available for DyGen and MikPoly}. 
For DyGen, we generate a training set by profiling memory-feasible tile configurations and their loop orderings across our benchmark layers. 
An MLP is trained to predict the optimal tile shape and loop ordering and is subsequently distilled into degree-6 polynomials for runtime deployment through our metadata generation flow. 
For MikPoly, we generate libraries of fixed-shape convolution kernels embedding tiling, using MATCH, and retain the best-performing implementations for each workload family. 
At runtime, dynamic operators are mapped by composing and, when necessary, padding the selected kernels, while full schedule latency is estimated from their profiled execution times.

Fig.~\ref{fig:sota_comparison_latency} (left) reports the latency of MobileNetV2-W1.0 (MBV2-W1.0), MobileNetV2-W0.5 (MBV2-W0.5)~\cite{sandler2018mobilenetv2}, and ResNet18 (RN-18)~\cite{he2016deep} across multiple input resolutions. 
The evaluated resolutions ($128$, $192$, $224$, and $320$ for MBV2; $64$, $96$, $128$, and $192$ for RN-18) emulate dynamic workloads, although EDMA supports arbitrary runtime tensor dimensions and operator shapes.
For each resolution, latency is normalized to the corresponding MATCH execution, whose schedules are generated offline. 
Our results show that \textit{EDMA consistently outperforms both DyGen and MikPoly}. 
DyGen requires, on average, $21.6\%$ more clock cycles than EDMA. 
Its direct schedule prediction frequently generates irregular tile shapes that underutilize hardware parallelism and create additional border tiles. 
Moreover, memory-infeasible predictions are not explicitly handled and must fall back to smaller tile configurations, further degrading performance.
MikPoly relies on a finite library of pre-generated kernels and often requires multiple kernel invocations or padded executions to cover dynamic operator shapes, resulting in an average slowdown of $1.65\times$ compared to EDMA.
In terms of code size (Fig.~\ref{fig:sota_comparison_latency} on the right), EDMA and DyGen share the same parametric kernels and require only $47.3$~kB of code. 
In contrast, MikPoly occupies $360.7$~kB ($7.6\times$ more), as it stores 40 pre-compiled kernels for each of the 13 kernel families used in our benchmarks.

Notably, EDMA remains close to the statically compiled MATCH baseline, with only a $10.9\%$ geometric-mean slowdown, despite MATCH being unable to support dynamic configurations. 
EDMA surpasses MATCH only on RN-i128 and RN-i192 (by $25.7\%$ and $7.0\%$, respectively), where its double-buffered tiling strategy, unsupported by MATCH, delivers lower Conv2D latency. 
For all other benchmarks, MATCH benefits from a more optimized depthwise implementation, albeit at the cost of additional data-transposition operations. 
Unlike EDMA, DyGen, and MikPoly, whose code footprint is independent of the runtime input resolution, MATCH generates resolution-specific executables. 
Supporting the four resolutions considered in our benchmarks therefore yields $6.2\times$, $6.8\times$, and $4.2\times$ higher code size than EDMA for MBV2-W0.5, MBV2-W1.0, and RN-18, respectively, while still limited to the precompiled resolutions.

Finally, EDMA requires $0.93$--$20.40$~Mcycles to perform runtime mapping and schedule generation, corresponding to only $2.29$--$7.39\%$ of the subsequent kernel execution time ($4.3\%$ on average). 
At a running frequency of 360~MHz, the resulting end-to-end latency, including runtime configuration, ranges from approximately $38.0$~ms for MBV2-W0.5-i128 ($13.67$~Mcycles) to $1.48$~s for RN-i192 ($533.20$~Mcycles).

%%%%%%%%%%%%%%%%%%%%%%%%%%%%%%%%
%%%%%%%%%% CONCLUSION %%%%%%%%%%
%%%%%%%%%%%%%%%%%%%%%%%%%%%%%%%%

\section{Conclusion}
This paper presented EDMA, an on-device mapping engine for dynamic-shape neural networks targeting extreme-edge accelerators. 
By combining a lightweight learned cost model with a greedy main-tile-shape search followed by a transfer-aware schedule generator, EDMA generates optimized hardware mappings directly on-device from runtime tensor dimensions. 
Evaluations on a RISC-V extreme-edge platform show that EDMA achieves throughput comparable to offline scheduling methods while requiring significantly fewer search steps, and outperforms state-of-the-art dynamic mappers by up to $5.81\times$ while remaining within $10.9\%$ of statically compiled deployments. 
These results demonstrate the feasibility of efficient fully dynamic neural-network execution under the stringent resource constraints of extreme-edge systems.

%%%%%%%%%%%%%%%%%%%%%%%%%%%%%%%%%%%%%
%%%%%%%%%% ACKNOWLEDGMENTS %%%%%%%%%%
%%%%%%%%%%%%%%%%%%%%%%%%%%%%%%%%%%%%%

\section*{Acknowledgement}

This work was supported by the Internal Funds KU Leuven under grant number C14/26/095.

%%%%%%%%%%%%%%%%%%%% 
%%% BIBLIOGRAPHY %%% 
%%%%%%%%%%%%%%%%%%%% 

\bibliographystyle{IEEEtran}
\bibliography{bibliography}

\end{document}